# X-ray line coincidence photopumping in astrophysical plasmas: recent work, future prospects and barriers to success

F. P. Keenan[1,2], S. J. Rose[3], D. J. Christian[4]

[1] School of Mathematics and Physics, Queen’s University Belfast, University Road, Belfast BT7 1NN, UK

[2] Corresponding author; email: f.keenan@qub.ac.uk

[3] Plasma Physics Group, Imperial College London, South Kensington Campus, London SW7 2AZ, UK

[4] Department of Physics and Astronomy, California State University Northridge, Northridge, CA 91330, USA

## Abstract

Line coincidence photopumping – when an emission line in one species pumps a transition in another at the same wavelength – has been extensively observed for many decades in astrophysical sources, with the Bowen fluorescence mechanism being the most famous example. However, the process has not been shown to occur in the X-ray regime. In this brief review we discuss work over the last few years on the search for X-ray photopumping in astrophysics, recent apparent success in identifying the process, barriers which exist that limit its detection, and **some** prospects for future research. The detection of X-ray photopumping potentially provides a powerful new diagnostic tool for independently determining plasma pathlengths in spatially-unresolved astrophysical sources. Given this, we hope that the review will encourage future research in this field.

## 1. Introduction

Line coincidence photopumping in the X-ray spectral region – where a transition in one species is radiatively excited by line emission in another at a coincident wavelength – has been extensively studied in the laboratory, primarily with the aim of developing X-ray lasers (see, for example, Bhagavatula 1976; Al’Miev et al. 2004; and the excellent review of X-ray laser research by Nilsen 2020). However, although X-ray photopumping has been routinely achieved under laboratory conditions, this is not the case for astrophysical plasmas. Line coincidence photopumping in astrophysical (nebular) sources was first recognised by Bowen (1934) – termed Bowen fluorescence – where emission from the He II 1s $^2S_{1/2}$ – 2p $^2P_{1/2,3/2}$ resonance lines at 303.80 Å pumps the O III $2p^2$ $^3P_2$ – 2p3d $^3P_2$ transition at the same wavelength. This leads to allowed lines of O III arising from the 2p3d $^3P_2$ level in the wavelength range 3133 – 3444 Å which are much more intense than would be expected in a nebula. Since the work of Bowen, several other instances of line intensity enhancements of atomic transitions due to line coincidence photopumping in astrophysical plasmas have been found, but the He II/O III scheme with pumping at 303.80 Å remains that at the shortest wavelength (see the summary by Hartman 2013).

However, some work over the last few years, discussed in Section 2, indicates that X-ray line coincidence photopumping does take place in astrophysical environments. Future possible research in this area, along with the barriers that exist to the detection of this process, are summarised in Section 3.

## 2. Detection of astrophysical X-ray line coincidence photopumping – current status

Sako (2003) undertook radiative transfer calculations for optically thick, highly ionised astrophysical media which indicated that the O VIII 1s $^2S_{1/2}$ – 2p $^2P_{1/2,3/2}$ lines at 18.97 Å photopump N VII 1s $^2S_{1/2}$ – 7p $^2P_{1/2,3/2}$ at the same wavelength, leading to enhancement in the latter. They suggested that the process might explain the anomalously high N/O abundance ratios in astronomical sources such as X-ray binaries, which had been attributed to non-solar chemical compositions for the plasmas (Jimenez-Garate et al. 2002). Unfortunately, the term diagram of N VII (see Figure 1 of Sako) means that all of the detectable transitions in this species other than 1s $^2S_{1/2}$ – 7p $^2P_{1/2,3/2}$ may be enhanced, due to decay from the 7p $^2P_{1/2,3/2}$ levels. Hence one cannot identify a line that would remain unaffected by photopumping and could be used as a benchmark to confirm the presence of the process via its intensity ratio to that of an enhanced transition.

More recently, Keenan et al. (2018) investigated the possibility that an X-ray line coincidence photopumping scheme demonstrated in the laboratory by Nilsen & Chandler (1991) and Porter et al. (1992) might be observed in astrophysics. In this scheme, shown in Figure 1, the Ne IX $1s^2\ {}^1S_0$ – 1s4p $^1P_1$ line at 11.00 Å is pumped by the $1s^2\ {}^1S_0$ – 1s2p $^1P_1$ resonance transition of Na X. Subsequent radiative decay from 1s4p $^1P_1$ leads to pumped lines at wavelengths ranging from 81 – 234 Å. Calculations of line enhancement factors – i.e. the intensity of an enhanced line divided by that predicted when no photopumping occurs – with the GALAXY code of Rose (1998) predicted significant enhancements for lines at 82.76, 224.34 and 233.52 Å, for plasma electron densities ($N_e$) and pathlengths (L) appropriate to solar and stellar flares. Results for the 82.76 Å line are shown in Figure 2.

It is important to note that it is impossible to determine if a line is enhanced simply from a measurement of its intensity (as in the Sako 2003 case), as changes in this quantity may be due to numerous reasons, such as variations in element or ionisation stage abundances relative to other species, or even the size of the emitting plasma. One must measure the line intensity relative to another transition from the same species that is predicted to be unaffected by enhancement. Hence the enhancement factor H of a line is given by

$$H = R_{obs}(\text{enhanced/unenhanced})/R_{theory}(\text{enhanced/unenhanced})$$

where $R_{obs}$ and $R_{theory}$ are the observed and theoretical emission line intensity ratios of the enhanced and unenhanced lines, respectively. An enhancement factor of $H > 1$ therefore indicates that the line is stronger than predicted.

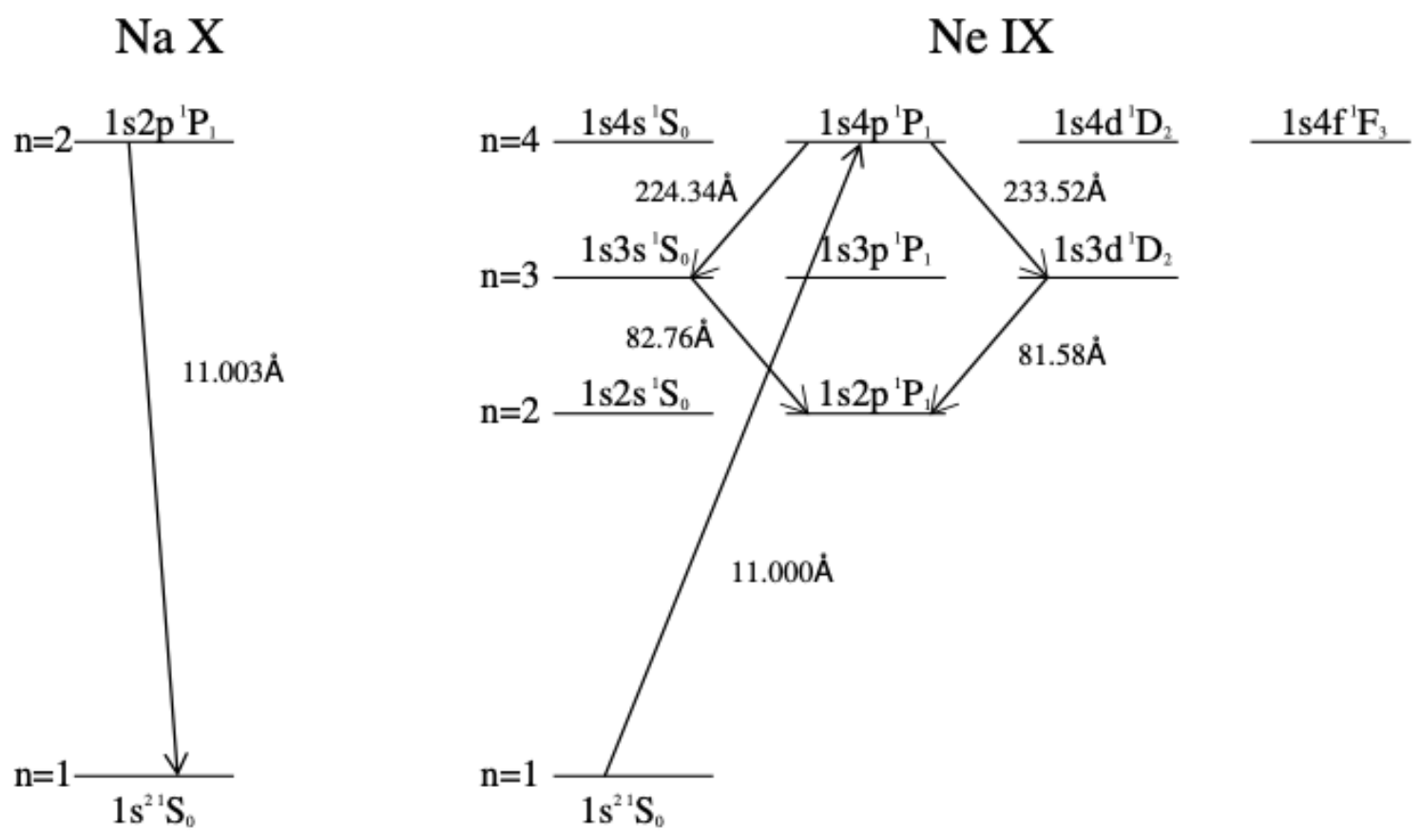

**Figure 1:** Energy level diagrams for Na X and Ne IX showing the X-ray photopumping scheme (reproduced with permission from Keenan et al. 2018). The $1s^2\ ^1S_0$ – $1s4p\ ^1P_1$ transition of Ne IX at 11.000 Å is photopumped by the $1s^2\ ^1S_0$ – $1s2p\ ^1P_1$ resonance line of Na at 11.003 Å. Subsequently, the electrons in $1s4p\ ^1P_1$ decay to $1s3s\ ^1S_0$ or $1s3d\ ^1D_2$, producing the 224.34 and 233.52 Å emission lines, respectively, which in turn both decay to $1s2p\ ^1P_1$, producing 82.76 and 81.58 Å, respectively. However, the enhancement in the 81.58 Å line is predicted to be a factor of 20 smaller than for 82.76 Å.

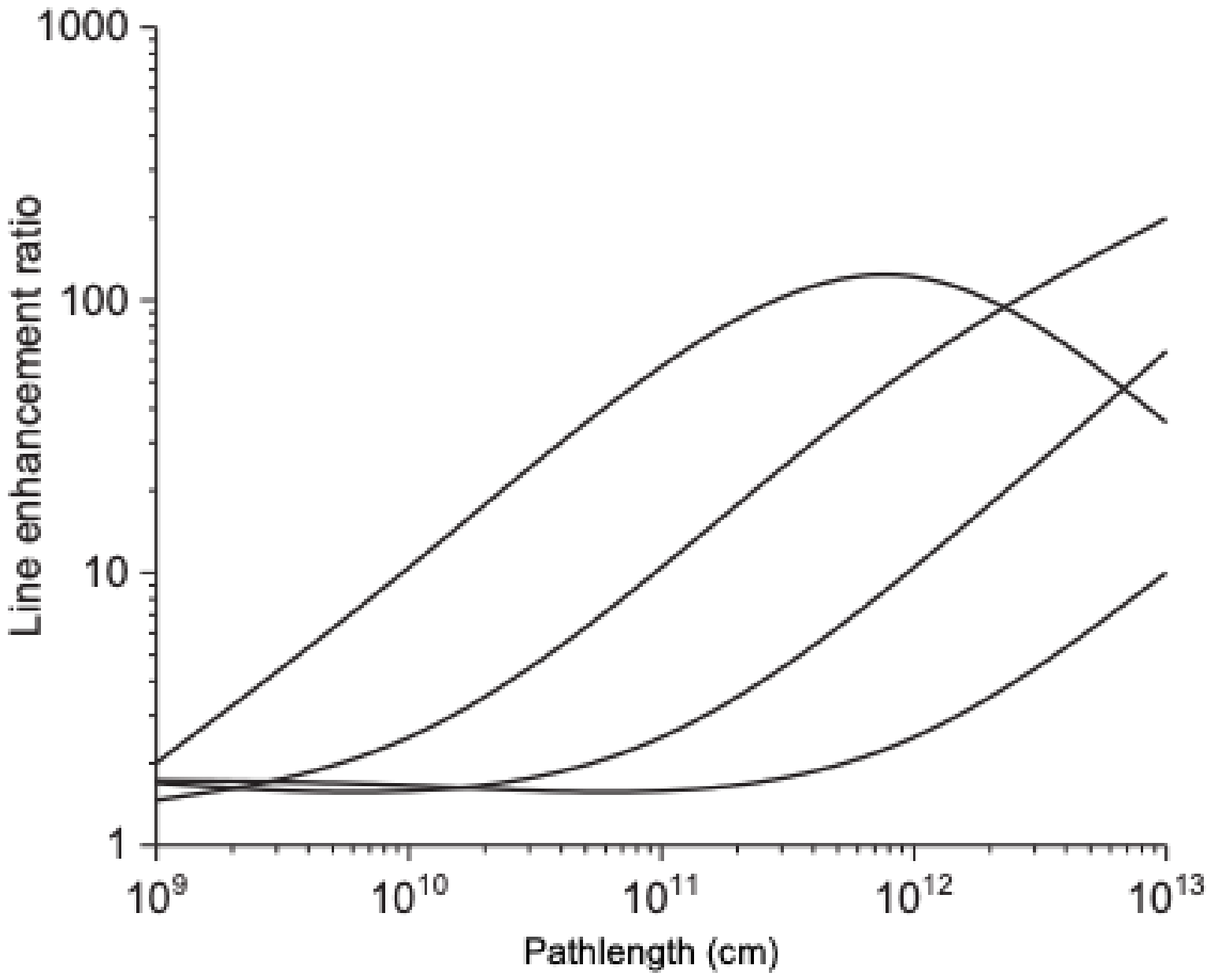

**Figure 2:** Plot (reproduced with permission from Keenan et al. 2018) of the enhancement factor (i.e. line intensity of the photopumped line divided by that when there is no pumping) for the 82.76 Å line of Ne IX, calculated with the GALAXY code (Rose 1998) as a function of pathlength L for values of electron density of (from bottom to top) $N_e = 10^{10}$, $10^{11}$, $10^{12}$ and $10^{13}$ $cm^{-3}$. The decrease in enhancement at large L for the $N_e = 10^{13}$ $cm^{-3}$ curve is due to the onset of opacity in the 82.76 Å line.

Unfortunately, both 224.34 and 233.52 Å are badly blended in both solar and stellar flare spectra, while 82.76 Å lies in a relatively unexplored wavelength region in terms of astrophysical observations. However, a solar flare rocket spectrum, covering ~ 10 – 100 Å at high resolution (0.02 Å), was obtained by Acton et al. (1985), and interestingly they list an unidentified line at 82.76 Å. Furthermore, the intensity of the line relative to that of the (unpumped) $1s^2\ ^1S_0 - 1s2p\ ^1P_1$ resonance transition at 13.45 Å was determined to be about a factor of 5 larger than expected in the absence of photopumping. The predicted enhancement in 82.76 Å from Figure 2 for the Acton et al. flare electron density and maximum solar flare pathlength was ~ 2, quite close to the observed result. Although this would appear encouraging, apparently providing evidence for X-ray photopumping in an astrophysical plasma, the reality is different. First of all, the Acton et al. spectrum was recorded on photographic film, and hence is of limited signal-to-noise. More importantly, it is no longer accessible for detailed re-analysis, so the quality of the 82.76 Å detection cannot be assessed. Furthermore, the reference line used to determine the degree of intensity enhancement lies at the other end of the flare spectral coverage, increasing possible errors in the relative instrument intensity calibration between the two transitions. Finally – and to the embarrassment of one of the present co-authors (FPK) – it was recently pointed out that Keenan et al. (2006) previously identified the 82.76 Å line in the flare spectrum as being due to Fe XV. A subsequent detailed re-analysis of the flare data by Christian et al. (2025) indicated that 82.76 Å is likely a blend of an enhanced Ne IX line and an Fe XV transition. Nevertheless, given the above, the results of Keenan et al. (2018) must be treated as very marginal at best, and perhaps only speculative.

It is clear from Figure 2 that the larger the plasma electron density and pathlength, the greater the degree of line enhancement. Flares in active late-type stars have much larger values of $N_e$ and L than the Sun (Mullan et al. 2006), making them ideal targets to search for line enhancement. Furthermore, the 82.76 Å line, plus other Ne IX transitions, are covered by the LETG grating on the Chandra satellite, which spans 1.2 – 175 Å, albeit at lower spectral resolution (0.05 Å) than the 0.02 Å of the Acton et al. (1985) data (Brinkman et al. 2000).

Given the above, Christian et al. (2025) selected 20 known flare stars from the Chandra satellite archive that had been observed with the LETG, including AB Dor, AD Leo and others. An analysis of this dataset revealed a relatively strong feature at 82.76 Å in the January 2001 observations of a large flare on HR 1099. A detailed analysis of this line plus the Ne IX feature at 13.45 Å, including a comparison with theoretical flare spectra to search for possible line blends, indicated that 82.76 Å is mostly due to Ne IX. The line is intensity enhanced by a factor of at least ~ 7 ± 3, with the theoretical value being in the range 5 – 16. However, we note that the latter was calculated for values of $N_e$ and L at the upper limits of those previously determined for HR 1099 flaring plasmas. Nevertheless, the work of Christian et al. would appear to confirm the detection, for the first time to our knowledge, of X-ray photopumping in an astrophysical source.

## 3. Future work on the detection of X-ray photopumping – and barriers to this

Although the result of Christian et al. (2025) is very encouraging, it is the only detection to date, with additional ones required to establish that X-ray photopumping at least sometimes takes place in astrophysical plasmas, even if not a common occurrence. We note that it is not just an interesting atomic process; as discussed by Keenan et al. (2018) it potentially provides a powerful diagnostic tool for independently determining the plasma pathlengths in spatially-unresolved astronomical sources. It is clear that, ideally, the astrophysical plasma would have certain characteristics that would optimise the probability of detecting photopumping. Specifically:

- large electron density and pathlength
- significant abundances of both the pumping and pumped elements
- pumped line to be in a well-studied wavelength region, preferably at high spectral resolution to reduce the impact of blending
- unpumped lines needed to determine the degree of line enhancement both exist and to be as close as possible to the pumped transition, to minimise uncertainties due to the instrument sensitivity calibration.

However, there are significant barriers to satisfying the above requirements. As previously noted, from Figure 2 the enhancement factor is very dependent on $N_e$ and L, with only significant values for $N_e > 10^{11}$ $cm^{-3}$ and $L > 10^{11.5}$ cm. These are quite close to the limits found, for example, for flaring loops in highly active late-type stars such as HR 1099, which have at best log $N_e$ ~ 12.7 and log L ~ 11.8, and usually much lower (Mullan et al. 2006). Hence any line enhancement factor is likely to be smaller than ~ 10, at least for stellar sources. Other coronal-type astrophysical plasmas, such as active galactic nuclei, have lower values of $N_e$ than stars but much larger pathlengths (Rodríguez-Ardila et al. 2025; Rodríguez-Ardila & Cerqueira-Campos 2025 and references therein). **It has been suggested** that X-ray photopumping has long been suspected as responsible for the origin of oxygen and nitrogen K-shell lines in planetary atmospheres (see, for example, Cravens et al. 2006). These sources may therefore be more suitable as targets to search for evidence of X-ray photopumping.

Both pumped and photopumped elements should ideally have significant astronomical abundances, so that any observed photopumped lines are relatively strong and hence less susceptible to blending. Unfortunately, this is not always the case. For example, on the scale log [H] = 12, the solar system abundances of Na and Ne in the Na X/Ne IX scheme are only log [Na] = 6.29 and log [Ne] = 8.15, compared to log [He] = 10.92 and log [O] = 8.76 (Lodders et al. 2025) in Bowen fluorescence, partly explain why the latter is relatively easy to detect. Hence some laboratory plasma schemes, such as that involving K XIX and K XVIII pumping Cl XVII (Hobbs et al. 2020) are **highly** unlikely to be found in astrophysics as the abundances of these elements are only log [K] = 5.09 and log [Cl] = 5.43.

Photopumped lines also need to be in a well-studied spectral region, preferably observed at high resolution and signal-to-noise. The Ne IX 82.76 Å feature is a case in point, with the solar flare spectrum recorded on photographic emulsion and no longer available, while the Chandra data for HR 1099 were obtained at lower resolution and hence line blending had to be carefully investigated (Christian et al. 2025). Lines which are not subject to photopumping should be both available and preferably close in wavelength to the photopumped transition. Once again, 82.76 Å is a good example of a somewhat unsatisfactory situation with the unpumped line being at 13.45 Å, at the far end of the Chandra LETG spectral coverage.

Are there any X-ray photopumping schemes that have at least some of the characteristics listed above that would facilitate the detection of this process? Sako (2003) notes the overlap in wavelengths between several Fe XVII lines between 16.78 – 17.10 Å and O VII transitions, plus Fe XVIII features at 16.00 and 16.07 Å that coincide with those due to O VIII. A potentially very interesting possibility is a scheme originally proposed for laboratory studies by Nilsen (1991). Nilsen uses jj-coupling notation to describe the levels which makes the translation to LS-coupling used in the astrophysical literature complicated. The scheme depicted in Figure 4 of Nilsen’s (1991) paper shows the 1s – $2p_{3/2}$ line in Ne X at 12.132 Å pumping the Fe XVII transition at 12.125 Å from the ground state to the $[2p_{1/2}]4d_{3/2}$ J=1 level.

This in turn decays, generating a number of 3p-3s Fe XVII lines of potentially enhanced intensity between 204 – 415 Å, although the two strongest are at 205 and 255 Å. Both Fe and Ne have significant abundance values, with lines from Fe XVII, in particular, routinely detected in astrophysical spectra. The relevant lines are also in a well-studied spectral region, at least in terms of solar observations. For example, Thomas & Neupert (1994) observed the Fe XVII lines in their SERTS rocket spectrum of an active region at a resolution of ~ 0.02 – 0.04 Å, although the low values of $N_e$ and L for solar active regions likely mean that no line enhancement would be detectable. However, numerous Fe XVII transitions have also been measured in solar flare observations with the Hinode satellite at a resolution of ~ 0.05 Å (Del Zanna 2008; Del Zanna & Ishikawa 2009), which should have larger electron densities and pathlengths. A detailed study of these spectra would be of great interest to investigate if photopumping is taking place, and potentially confirm that the Na X/Ne IX scheme is not an isolated case. Further observations of the latter are also clearly desirable, including (if available) in non-stellar sources such as the coronal regions of active galactic nuclei.

A reasonable question to ask (and indeed posed by a referee) is what level of significance would be required in an observation to definitively indicate the occurrence of X-ray photopumping? Currently, the experimental line enhancement factors have only been determined at around the 1-sigma level (68.3% confidence level), while 2-sigma (95.5% confidence) and ideally 3-sigma (99.7% confidence) would be desirable. To achieve this, clearly the photopumped line should be from an astrophysically abundant element (to maximise its intensity), and either be in a spectral region with few blending lines or observed at very high resolution to minimise their effect. The unpumped line (needed to determine the enhancement factor) also needs to be intense and preferably close to the photopumped feature to reduce errors due to the instrument intensity calibration. Considering these requirements, currently the most likely candidate for a significant detection is the Ne X/Fe XVII scheme discussed above.

Given the above discussion, the requirements for detection instruments depend crucially on the specifics of the plasma being observed, and are hence hard to quantify. For example, if the plasma is a large $N_e$ and L source, the enhancement factor will be large (from Figure 2, possibly a value of 10 or greater), reducing the need for high S/N observational data. However, it would still be important that the line is not badly blended. By contrast, the enhancement for a line from a species with a low abundance is likely to be intrinsically small, making detection more difficult. In this regard, we can probably set a lower limit to the abundances of both the photopumping and photopumped elements. The abundances of Na and Ne in the Na X/Ne IX scheme are log [Na] = 6.29 and log [Ne] = 8.15, leading to a relatively weak enhancement detection by Christian et al. (2025). This suggests that photopumping schemes involving elements with abundances log [A] < 6 are not good candidates in searches for photopumping. This is one reason why the Ne X/Fe XVII scheme discussed above is promising, as Fe has an abundance of log [Fe] = 7.51 (Lodders et al. 2025).

As noted at the start of this paper, and made clear from the subsequent discussion, there has been very little research on the topic of X-ray photopumping in astrophysical sources. We hope that our review, in particular our highlighting the barriers to the detection of this atomic process and suggestions for further avenues of investigation, will encourage future research in this field.

**Disclosure statement**

The authors report there are no competing interests to declare.

**Funding**

No external grant funding was received to support the preparation of this paper.

**Acknowledgements**

We thank the Oxford University Press and Monthly Notices of the Royal Astronomical Society for copyright permission to re-use Figures 1 and 2 from Keenan et al. (2018).

**References**

Acton L. W., Bruner M. E., Brown W. A., Fawcett B. C. et al. 1985, Astrophys. J., **291**, 865.

Al’Miev I. R., Lu X., Rose S. J. et al. 2004, J. Quant. Spectrosc. Rad. Transfer, **83**, 203.

Bhagavatula V. A. 1976, J. Appl. Phys., **47**, 4535.

Bowen I. S. 1934, Publ. Astron. Soc. Pacific, **46**, 146.

Brinkman A. C., Gunsing C. J. T., Kaastra J. S. et al. 2000, Astrophys. J., **530**, L111.

Christian D. J., Keenan F. P., Rose S. J. et al. 2025, Publ. Astron. Soc. Pacific, **137**, 124201.

Cravens T. E., Clark J., Bhardwaj A. et al. 2006, J. Geophys. Research, 111, A07308.

Del Zanna G. 2008, Astron. Astrophys., **481**, L69.

Del Zanna G. & Ishikawa Y. 2009, Astron. Astrophys., **508**, 1517.

Hartman H. 2013, Springer Series on Atomic, Optical and Plasma Physics, **76**, 189.

Hobbs L. M. R., Burridge D., Hill M. P. et al. 2020, Phys. Rev. A, **101**, 053431.

Jimenez-Garate M. A., Hailey C. J., den Herder J. W. et al. 2002, Astrophys. J., **578**, 391.

Keenan F. P., Drake J. J., Chung S. et al. 2006, Astrophys. J., **645**, 597.

Keenan F. P., Poppenhaeger K., Mathioudakis M. et al. 2018, Mon. Not. R. Astr. Soc., **474**, 3782.

Lodders K., Bergemann M., Palme H. 2025, Space Sci. Rev., **221**, 23.

Mullan D. J., Mathioudakis M., Bloomfield D. S. et al. 2006, Astrophys. J. Suppl.,**164**, 173.

Nilsen J. 1991, J. Quant. Spectrosc. Rad. Transfer, **46**, 547.

Nilsen J. 2020, Int. Conf. X-ray Lasers, Proc. SPIE, 1**1886**, 1188604.

Nilsen J. & Chandler E. 1991, Phys. Rev. A, **44**, 4591.

Porter J. L., Spielman R. B., Matzen M. K. et al. 1992, Phys. Rev. Lett., **68**, 796.

Rodríguez-Ardila A. & Cerqueira-Campos F. 2025, Frontiers Astron. Space Sci., **12**, 1548632.

Rodríguez-Ardila A., Fonseca-Faria M. A., Dahmer-Hahn L. G. et al. 2025, Mon. Not. R. Astr. Soc., **538**, 2800.

Rose S. J. 1998, J. Phys. B, **31**, 2129.

Sako M. 2003, Astrophys. J., **594**, 1108.

Thomas R. J. & Neupert W. M. 1994, Astrophys. J. Suppl., **91**, 461.